# Electron-beam-controlled gas-liquid interface dynamics of water in confinement

Carina Hedrich,[1,‡,*] Hongyu Sun,[2,‡] Arixin Bo,[2] Tobias Krekeler,[1] Patrick Huber,[3,4,5,6] Ronald Spruit,[2] Eva Bladt,[2] and Martin Ritter.[1]

[1] Electron Microscopy Unit (BeEM), Hamburg University of Technology, Hamburg, Germany
[2] DENSsolutions, Delft, The Netherlands
[3] Institute for Materials and X-ray Physics, Hamburg University of Technology, Hamburg, Germany
[4] Centre for X-ray and Nano Science (CXNS), Deutsches Elektronen-Synchrotron DESY, Hamburg, Germany
[5] Centre for Molecular Water Science CMWS, Deutsches Elektronen-Synchrotron DESY, Hamburg, Germany
[6] United Nations University Hub on Engineering to Face Climate Change at the Hamburg University of Technology, United Nations University Institute of Water, Environment and Health, Hamburg, Germany

[‡] These authors contributed equally.
* Corresponding author

Corresponding author address:
Carina Hedrich
Electron Microscopy Unit (BeEM)
Hamburg University of Technology
Eißendorfer Straße 42
21073 Hamburg, Germany
carina.hedrich@tuhh.de

## Abstract

Gas–liquid interfaces in confined spaces are crucial in governing liquid imbibition, fluid transport, and interfacial processes in nanostructured materials. Understanding their dynamics is essential for elucidating confinement-dependent phenomena and developing nanostructures for applications in catalysis, energy storage, and nanofluidics. However, directly observing and manipulating these interfaces remains challenging because of their nanoscale dimensions and the limitations of conventional ensemble-averaged characterization techniques.

In this work, we demonstrate a liquid-phase transmission electron microscopy (LPTEM) approach to generate and control gas–liquid interfaces inside individual amorphous carbon-based nanotubes that are produced by an *in situ* TEM heating step. Subsequently, the nanotubes are exposed to an aqueous environment and gas bubbles within the water-filled nanotubes are intentionally induced by the electron beam, turning usually undesired bubble generation into an active tool. Further alterations of the electron flux density result in water meniscus motion inside the nanotubes. The electron flux density profile is transferred to the relative meniscus position with a delay of a few seconds, depending on the electron flux density level and its history. Water meniscus motion can not only be initiated but also be reversed or stopped by tuning the electron flux density. The meniscus acts as a manometer for the gas content of the bubble, and its position reports the balance between bubble pressure and local Laplace pressure. These results establish electron-flux-density modulation in LPTEM as a means of actively manipulating gas–liquid interfaces under confinement and provide a route for real-time investigation of confined multiphase dynamics in individual nanostructures.

# 1. Introduction

Chemistry in confined spaces has evolved into a major research field for synthesis and application of nanostructures during the last decades.[1,2] The spatial confinement provokes interactions and phenomena that do not occur in bulk phase.[1–3] Hence, several applications, for example energy generation,[4,5] catalysis,[1,3] materials synthesis,[2,6] and (opto-) electronics,[1,2,7] can benefit from confinement effects. Fundamental studies of liquids in nanoconfinement are essential to fully understand their impact on the aforementioned applications. For instance, imbibition of nanostructures by liquids is a prerequisite for many processes of interest. On rough or hydrophilic walls, water instead forms a sticking boundary layer, and spontaneous imbibition follows a Lucas–Washburn law[8] with a reduced hydraulic radius.[9–11] Imbibition is the advance of menisci into pores, and the classical picture can fail where wall interactions, slip or confinement-induced structuring dominate.[11] Examples from nature demonstrate that the nanostructure morphology and material composition affect the imbibition.[12] Consequently, understanding the mechanisms of nanostructure imbibition by liquids in detail and being able to observe individual menisci is pivotal to tailor the structures for distinct applications such as energy generation or fluidics.

However, the suitability of *in situ* characterization techniques is often limited for liquids in confined spaces such as nanostructures. Most experimental studies of liquids in confined spaces are based on ensemble-averaged methods. *In situ* X-ray-based methods are typically restricted to resolving features above tens of nanometers.[13,14] In contrast, transmission electron microscopy provides picometer resolution in high vacuum conditions.[15] Depending on the experimental conditions, resolution on the Ångström to nanometer scale is obtained when liquid phase TEM (LPTEM) is applied.[16–18] Hence, LPTEM offers the possibility to characterize liquids and their dynamics in individual nanometer-sized confined spaces such as pores or nanotubes.

Despite the importance of liquid imbibition in nanostructures, such experiments face two practical challenges. First, liquids must be introduced into the confined geometry. Capillary filling of nanotubes depends on wettability, surface tension, diameter, morphology and open ends; closed or partially blocked channels and trapped gas can prevent complete filling, which makes reproducible starting conditions difficult. Second, a gas–liquid interface must be created at a defined position and moved in a controlled way. Although gas bubbles and menisci can form spontaneously or through external stimuli, controlling their nucleation, location, and subsequent evolution inside individual nanostructures is not straightforward. In LPTEM, electron-beam-induced radiolysis can generate gas species and promote bubble formation in the liquid phase.[19] However, this phenomenon is commonly regarded as an unwanted effect that can interfere with imaging and analysis. Harnessing electron-beam-induced processes as a means of intentionally generating and manipulating gas–liquid interfaces could therefore provide a new opportunity to investigate interfacial dynamics under nanoconfinement.

In this work, we apply *in situ* LPTEM to investigate and manipulate gas–liquid interfaces within individual nanostructures. Amorphous carbon-based nanotubes with diameters ranging from 20 to 80 nm are used as model systems to study water menisci under nanoscale confinement. By increasing the electron flux density, we demonstrate the intentional generation of gas bubbles inside water-filled nanotubes. Furthermore, by dynamically tuning the electron flux density through electron-beam focusing and defocusing, we achieve controlled water meniscus motion: the direction and velocity follow the applied electron flux density profile, and the meniscus motion can be also stopped or reversed. The meniscus motion responds with a delay of a few seconds that depends on the electron flux density history. This approach demonstrates the potential of electron-flux-density modulation not only as an imaging parameter but also as an active stimulus for manipulating gas–liquid interfaces in confined geometries. It provides a platform for real-time investigation of heterogeneous interfacial dynamics and liquid transport in individual nanostructures, with potential extension to different materials, geometries, and liquid environments.

# 2. Materials and methods

All chemicals were used as purchased without further purification. TEM imaging was conducted at 200 kV using a JEOL JEM-F200 equipped with a cold FEG and a Gatan Metro *in situ* counting camera. The Climate Infinity system (DENSsolutions B.V., The Netherlands) consisting of gas heating chips and *in situ* TEM holder was utilized for the experiments.

### 2.1 *In situ* nanotube preparation

Ag nanowires were synthesized by a one-pot polyol method in the presence of poly(vinyl pyrrolidone) (PVP) as reported by Parente *et al*.[20] PVP (MW ≈ 55,000, 0.3 g) was dissolved in anhydrous ethylene glycol (20 mL) and heated to 160 °C under vigorous stirring. Silver chloride (AgCl, 20 mg) was added as nucleating mediator. Upon the rapid injection of silver nitrate ($AgNO_3$, 0.1 g), the reaction vessel was sealed to prevent gas escape, promoting uniform 1D growth. After 30 min reaction time, the final product was diluted with ethanol, collected by centrifugation, and dispersed in ethanol (about 5 mg $mL^{-1}$).

To synthesize amorphous carbon-based nanotubes, Ag nanowire dispersion (0.2 µL) was drop-cast onto a gas heating chip (Climate Infinity, DENSsolutions). The chip was assembled into the Climate Infinity holder and inserted into the microscope. The sample was quickly heated to 750 °C (10 °C/s) in vacuum and kept at the temperature for 30 min. Afterwards, the temperature was decreased to room temperature.

### 2.2 *In situ* liquid phase TEM characterization

After the *in situ* synthesis of amorphous carbon-based nanotubes, the gas heating chip was removed from the holder and a droplet of DI water (0.5 µL) was dispersed on top of the sample. Another droplet (0.5 µL) was dispersed after 30 min and the liquid sample was sealed in a Nano-Reactor comprising the gas heating functional chip and a seal chip. Subsequent to chip assembly and leak test, the holder (Climate Infinity, DENSsolutions) was inserted into the microscope for *in situ* experiments. After optimizing the focus on the nanotubes of interest, the objective lens was slightly defocused on purpose to improve the contrast between the nanotube walls and their aqueous surrounding. Bubbles inside individual water-filled nanotubes were generated by focusing the electron beam to increase the electron flux density. At least one end of a bubble, i.e., one water meniscus, was imaged during the experiments. After bubble formation, the water menisci were monitored and captured over time at frame rates of either 10 fps or 5.13 fps. In some experiments, the electron beam was further focused or defocused to increase or decrease the electron flux density, respectively. Applied electron flux densities $\phi$ varied between 3 $e^-/Å^2s$ and 69 $e^-/Å^2s$ depending on the experiment. Accordingly, the utilized conditions for the electron beam resulted in dose rates $\Psi$ between $1.6 \cdot 10^7$ Gy/s and $4.4 \cdot 10^7$ Gy/s by assuming an inelastic mean free path $\lambda_{\mathrm{IMFP}}$ of 238 nm,[21] stopping power $S$ of 2.798 MeV $cm^2/g$,[22] liquid thickness $z_{\mathrm{L}}$ of 100 nm within the *in situ* chip, and applying the following equation $\Psi = \frac{\phi}{e} S(1 + \frac{z_{\mathrm{L}}}{\lambda_{\mathrm{IMFP}}})$.[23]

### 2.3 Data analysis

Image counts per pixel were extracted from the respective image metadata using a Python script and converted into the electron flux densities following calibration. To analyze the menisci propagation, all images were filtered by applying a non-local means filter with automatic sigma estimation in Fiji.[24–26] Distances between a fixed reference point per experiment and the meniscus tip position were measured in Fiji. The difference between the meniscus position at time $t$ and the initial meniscus position at $t = 0$ s was calculated and is denoted as relative meniscus position. Prior to extracting the image stacks as movies, all image stacks were processed in DigitalMicrograph (Gatan) by combining and averaging every 10 images to improve the signal-to-noise ratios. Note that this procedure was only applied for creating movie files. The meniscus position analysis was based on the original individual images.

## 3. Results and Discussion

### 3.1 *In situ* nanotube preparation

Amorphous carbon-based nanotubes are obtained after *in situ* thermal annealing of PVP-capped silver nanowires as shown in Figure 1. After purification during the synthesis, a residual thin layer of PVP remains strongly adsorbed to the nanowire surface. Using the inner Ag nanowires as sacrificial templates, the surface PVP layer can act as precursor for carbon-based nanotubes in a controlled vacuum calcination process. It should be mentioned that the nanotubes can only be obtained by heating in vacuum or a reducing environment. Under oxidizing condition, the surface ligand can be oxidized and removed, leading to the formation of discrete and finely distributed Ag nanoparticles caused by the Rayleigh instability during the heat treatment.[27]

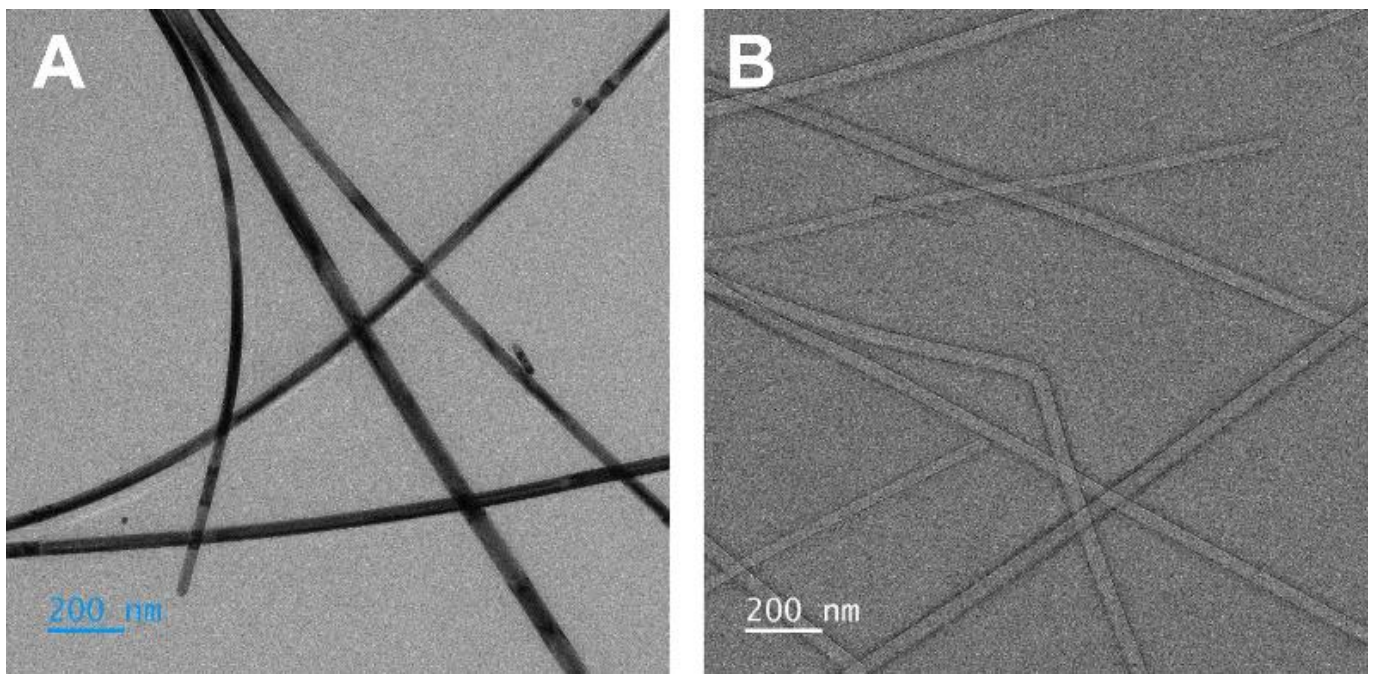

**Figure 1**. *In situ* fabrication of amorphous carbon-based nanotubes by heat treatment in vacuum. TEM images of (A) PVP-capped Ag nanowires before and (B) resulting amorphous carbon-based nanotubes after the *in situ* TEM heating. Two movies showing the fabrication are displayed as Movie S1 and Movie S2 in the supporting material.

The nanotubes feature inner diameters between about 20 to 80 nm corresponding to the diameters of the former Ag nanowires. Most tubes feature variations of their diameters along their long axis and many tubes have at least one open end. Tube walls are about 2 to 8 nm in thickness. Note that the tubes are amorphous opposed to crystalline carbon nanotubes (CNTs). Hence, the *in situ* prepared tubes of this article are in the following denoted as amorphous carbon-based nanotubes. The amorphous carbon-based nanotube’s walls can be penetrated by water and they are rougher compared to crystalline CNTs which both affects the wetting behavior.

## 3.2 Gas bubble generation and water meniscus motion

Water fills the amorphous carbon-based nanotubes after dispersal on top of the *in situ* TEM chip. The subsequent assembly of the chips in the *in situ* TEM holder traps excess water in between the functional and the seal chip. Based on the amorphous nature of the carbon walls and open ends of most nanotubes, the fluid inside the nanotubes can interact and exchange with the nanotubes’ aqueous surrounding.

Focusing the electron beam on a water-filled nanotube to increase the electron flux density can generate gas bubbles within the tube as shown in Figure 2. The bubbles’ water menisci at the phase interfaces are clearly visible in the TEM images. The effect of bubble generation in liquid environment has already been reported in elsewhere.[16,19] Bubble generation is caused by beam-induced effects in the liquid that lead to heating and/or radiolytic species generation and both possible pathways can contribute to the gas bubble formation with major influence from radiolysis.[16,19]

Apart from generating such water menisci, subsequently altering the electron flux density can induce meniscus motion. The direction and velocity of the meniscus motion depend on the applied electron flux density as depicted in Figure 2A. For the analyzed gas bubble and nanotube, the meniscus moves in positive direction, i.e., towards the water phase of the initial meniscus position, during the first 10.6 s of the experiment (zone I in Figure 2A). Between 10.6 s and 54.7 s (zone II in Figure 2A), the relative meniscus position recedes towards the gaseous phase, exceeding the initial position. The gas bubble remains existent and does not collapse as depicted in the TEM images (Figure 2G-H) and Movie SI1. The relative meniscus position moves towards the liquid phase again up to 63.8 s as depicted in zone III in Figure 2A. Zone IV comprises a mixture of alternating relative meniscus position decrease and increase sequences within the remaining experiment.

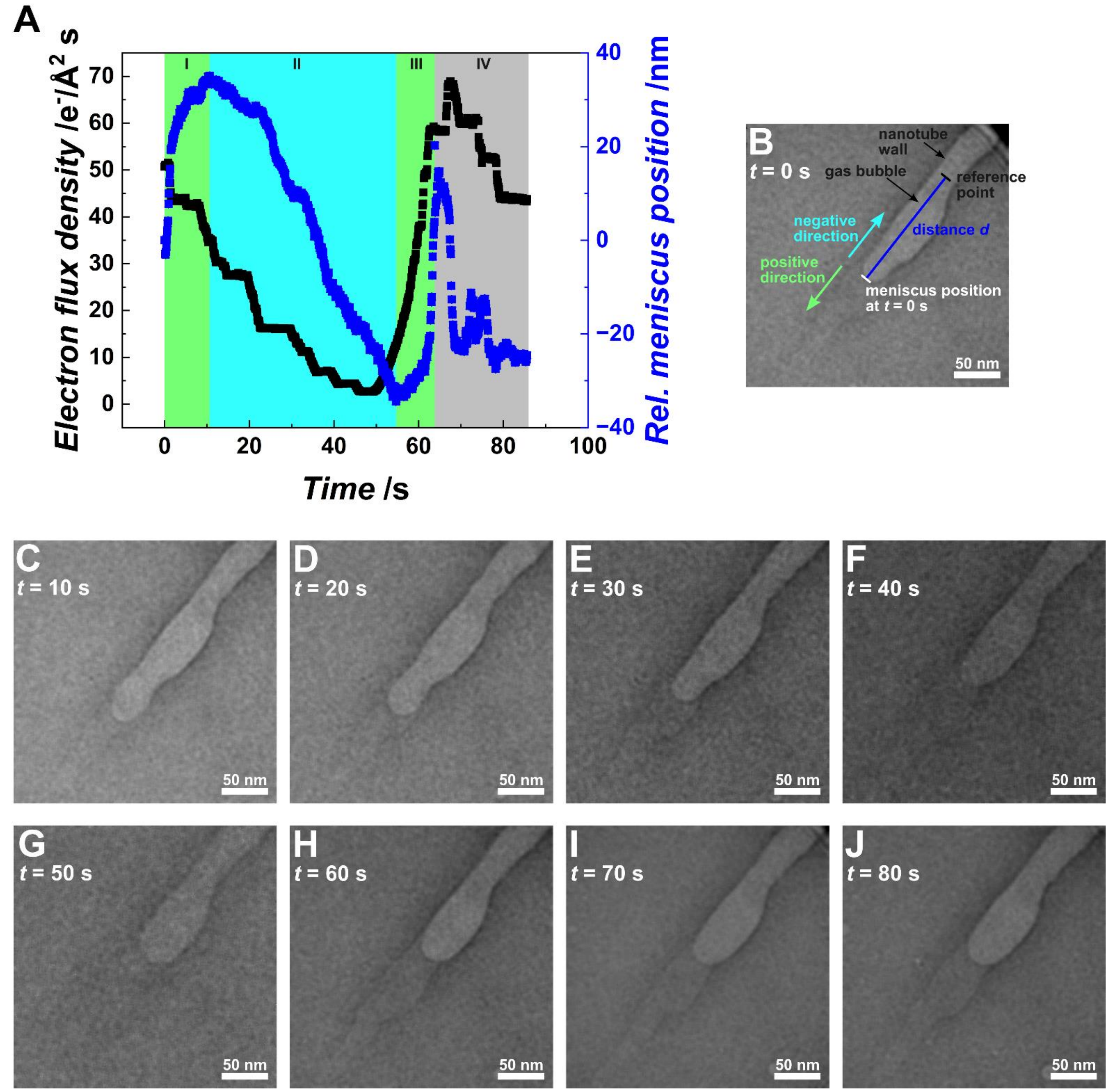

**Figure 2**. Propagation of a water meniscus in an amorphous carbon-based nanotube following electron flux density alteration. (A) Correlation between electron flux density alteration over time and the resulting change of relative water meniscus position inside the nanotube with respect to the initial meniscus position at $t = 0$ s. Zones I-IV mark timespans in which the relative meniscus position increases (green), decreases (blue), or varies (grey). (B) TEM image of the analyzed bubble and water meniscus inside a nanotube. The blue line shows the meniscus position measurement between a reference point inside the nanotube and the meniscus tip. Positive and negative directions of meniscus motion compared to the position at $t = 0$ s are indicated. (C-J) Exemplary TEM images of electron beam-controlled meniscus propagation at different times. The nanotube diameter varies between 23 and 43 nm along the regions covered by the gas bubble. The full movie is available as Movie S3 in the supporting material.

Comparing the profile of the electron flux density over time versus the relative meniscus position suggests that the meniscus motion follows the electron flux density profile. However, there is a varying time delay of some seconds between both profiles. The delay is most pronounced when comparing zone I and zone II: while the electron flux density is decreased in zone I from 52 $e^-/Å^2s$ to 35 $e^-/Å^2s$, the relative meniscus position still increases during zone I and a position decrease occurs in zone II. In zone II the electron flux density is further decreased to 3 $e^-/Å^2s$ before it is increased to 10 $e^-/Å^2s$. Moreover, the time delay between both profiles reduces towards the end of zone II. We assume that the time delay between both declining profiles is a consequence of relaxation of the gas bubble forming processes over time. Since such relaxation processes compete with the generation and accumulation of new gas species due to the beam-induced effects mentioned above and in agreement with previous reports,[19,28] it will take some seconds until electron flux density alterations are observable as meniscus motion. In this work, the meniscus motion acts as a manometer for the gas volume in the bubble: the gas pressure inside the bubble has to equal the sum of liquid pressure and Laplace pressure of the water at the gas-liquid interphase in order to keep the meniscus position stable. In detail, for a bubble containing $n$ moles of gas at temperature $T$ in a tube of local radius $r(x)$, the quasistatic equilibrium at the meniscus is described by

$$P_g = \frac{nRT}{V(x)} = P_l + \frac{2\gamma\cos(\theta)}{r(x)} \tag{1}$$

where $P_g$ denotes the gas pressure, $V(x)$ the bubble volume with the meniscus at position x, $P_l \approx 1$ bar the liquid pressure, $\gamma$ the surface tension of the liquid, and $\theta$ the contact angle. The menisci observed in this work are hemispherical with contact angle below 10 °. Hence, the Laplace term of equation (1) dominates the gas pressure at the meniscus and the equation simplifies to

$$P_g \approx P_l + \frac{2\gamma}{r(x)} \tag{2}$$

Considering the surface tension of water at 25 °C $\gamma = 72$ mN/m,[29] the pressures at the meniscus of the bubble shown in Figure 2 are in the range from approximately 68 bar to 126 bar corresponding to the local nanotube diameters between 43 and 23 nm, respectively, in which the meniscus is observed. Non-ideality of the gases inside the bubble at these pressures might slightly change the values by a few percent but is neglected herein. Equation (1) turns the meniscus into a manometer. Its position reports the gas content $n$, and its velocity is defined by the net rate of gas exchange between bubble and liquid or by generation and loss of gas phase species. In a uniform tube a change of $n$ – for example caused by a change of radiolytic gas generation rate due to electron flux density modification – moves the meniscus at constant pressure. In a narrowing tube, advancing the meniscus in positive direction requires an increasing pressure. Required pressures inside gas bubbles in nanoconfinement as a function of pore diameter are depicted in Figure S8 of the supporting information.

Different relative meniscus positions are obtained for the same electron flux densities at different points in time during the experiment – even when considering the time delay between both profiles. The extent of bubble volume change and, hence, meniscus motion depends not only on the current electron flux density level but also on the previously applied electron flux density levels and their cumulative dose because they influence the gas pressure inside the bubble. This observation could also be explained by the assumption of competing processes described above. Since the electron flux density profile prior to zone I was not recorded, a quantitative comparison of relative meniscus positions as a function of the electron flux density is limited here and would require full electron flux history.

Electron flux density alterations for controlling water meniscus motion are also successfully applied for different nanotube diameters and morphologies as displayed in Figure 3 and Figure 4. Since the degree of focusing the electron beam on specific nanotubes is adjusted until a gas bubble inside the tube is formed, the absolute values of the electron flux densities differ between the presented measurements. Thus, the experiments are herein only qualitatively compared. In agreement with the observed meniscus motion in positive and negative direction upon electron flux density increase and decrease in Figure 2, such effects are also observed for the water menisci inside the investigated carbon-based nanotubes in Figure 3 and Figure 4. While an initially constant low electron flux density of about 6.5 $e^-/Å^2s$ results in an almost uniform positive motion of the relative meniscus position, changes in the meniscus position get slower after about 15 s (Figure 3A). An increase of the flux density after 20 s is transferred to a faster positive meniscus motion after approximately 25 s. Shortly before the end of the movie at 35 s, where the nanotube widens after the meniscus passed a diameter narrowing, the meniscus jumps forward by 53 nm within 1.2 s. The jump is shown in detail in Figure 3B and Movie S4. Such phenomenon is known as so-called Haines jump[30] and is caused by an instability of the gas bubble upon pore diameter widening after a throat. In a narrowing the meniscus is always stable. Contrary, in a widening, it is stable only if the bubble is short compared to the pore radius; an elongated bubble with a length higher than the tube radius $r$ is a soft gas reservoir, and almost any widening destabilizes it. In this case, the meniscus runs forward until the expanded gas again balances the Laplace pressure. The meniscus in Figure 3A and Movie S4 progresses at 2 nm/s to 14 nm/s between 26 and 35 s through a gradual narrowing of the channel, in which the inner radius decreases from about 22 to 19 nm, so that the Laplace pressure required to advance the gas rises from about 65 to 76 bar. Beyond the narrowest point, the channel widens to a radius of 30 nm, where only ≈ 48 bar are required, about one third less. To the best of our knowledge, this is the first observation of a Haines jump in a nanometer sized pore.

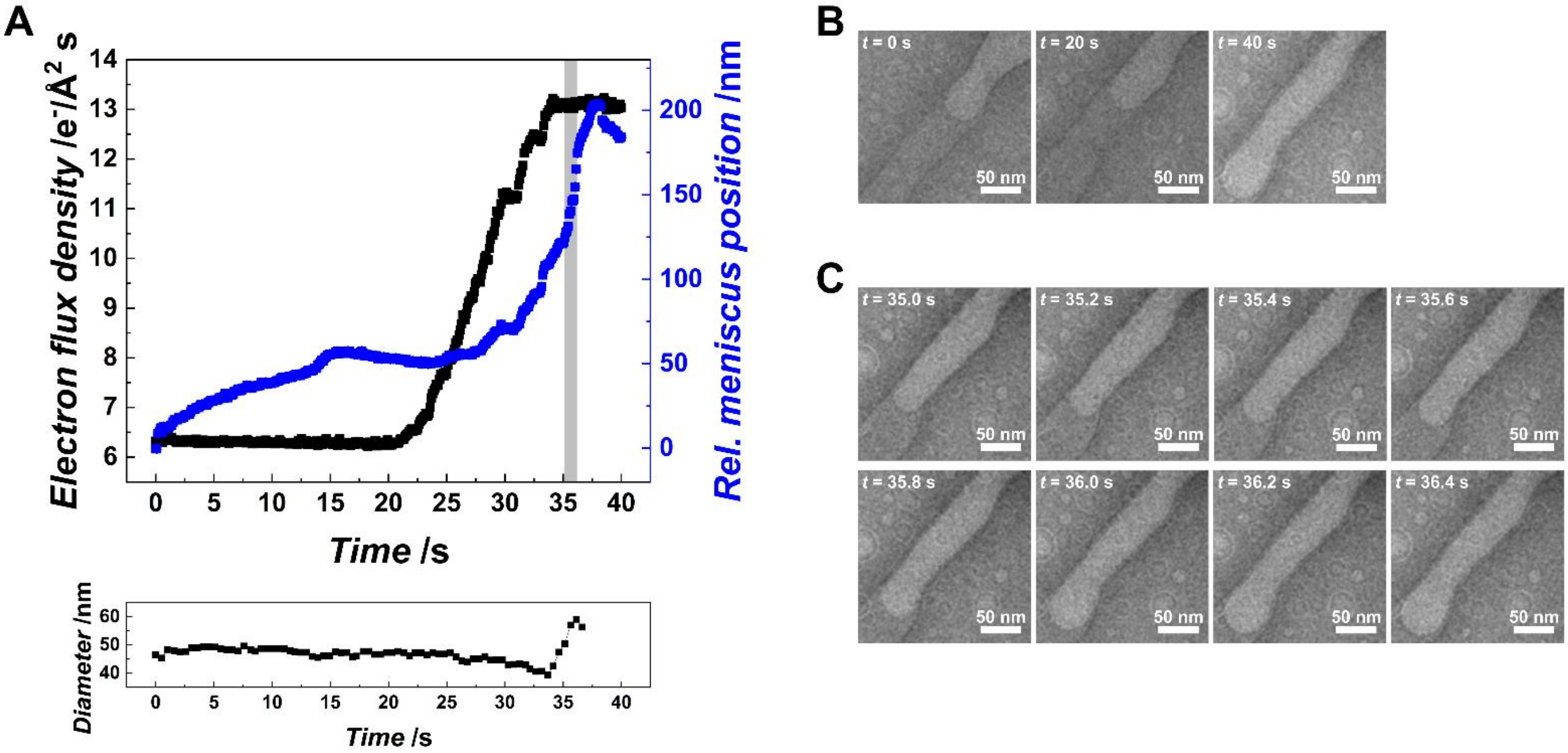

**Figure 3**. Correlations between electron flux density and relative meniscus positions of a gas bubbles in a water-filled carbon-based nanotube with varying diameter along the tube axis. with different diameters. (A) The relative meniscus position follows the electron flux density profile with few seconds time delay. A Haines jump where the meniscus jumps forward several nanometers in about 1 s is marked by the gray area. The jump is caused by gas bubble instability upon pore diameter widening after passing through a throat. Nanotube diameter at meniscus position over time is depicted in the lower graph. (B) The TEM images depict the menisci positions at initial, intermediate, and final time of each experiment, respectively. Note that the tube position within the images shifted between $t$ = 0 s and $t$ = 20 s. Thus, relative meniscus positions are analyzed. (C) Individual frames of meniscus position before during a Haines jump upon meniscus propagation into a wider diameter region of the tube. The complete movie of the entire time span is included in the SI as Movie S4. Nanotube inner diameters were in the range of 39-59 nm.

In Figure 4A, a nanotube with a diameter between 45 nm and 77 nm was exposed to an electron flux density of about 32 $e^-/Å^2s$ between 0.7 s and 20.3 s of the experiment after gas bubble generation. The resulting bubble grew in positive direction until approx. 23 s. Afterwards, the relative bubble size growth slows down before the bubble size remains almost constant correlating to the decreased electron flux density of 3 $e^-/Å^2s$ after 20.3 s. Since both menisci of the bubble are visible in this experiment, the complete bubble size along the nanotube direction, i.e., distance between both water menisci, is analyzed. In the initial phase of the experiment both menisci moved in their respective positive direction. Later, the position of the meniscus on the lower right of the TEM images stays stable while the motion of the other meniscus is still observed. The diameter of the carbon-based nanotube declines from about 77 nm to 45 nm in the lower right corner of the TEM image which might hinder further expansion of the gas bubble in this direction.

The electron flux density is kept mostly stable around 18 $e^-/Å^2s$ in Figure 4B and corresponding small changes of the relative meniscus position occur. As depicted in the TEM images, this nanotube’s wall structure appears to be not consistent along the tube. Hence, the analysis focuses on the lower right part up to the water meniscus, whose position was almost stable. A lower electron flux density of about 10 $e^-/Å^2s$ is applied for 36 s to the nanotube in Figure 4C after a gas bubble is generated. The water meniscus moves into the positive direction throughout the entire experiment. This motion is mostly linear from 0 s to 22 s at 2.8 nm/s velocity and decreases to 1.0 nm/s afterwards. Here it has to be noted that the tube diameter reduces from 35 nm at the initial meniscus position down to 21 nm at the final position. In contrast to Figure 4A, a meniscus motion towards the smaller diameter is observed which could also be related to the respective morphology of the studied nanotubes and the present gas pressures.

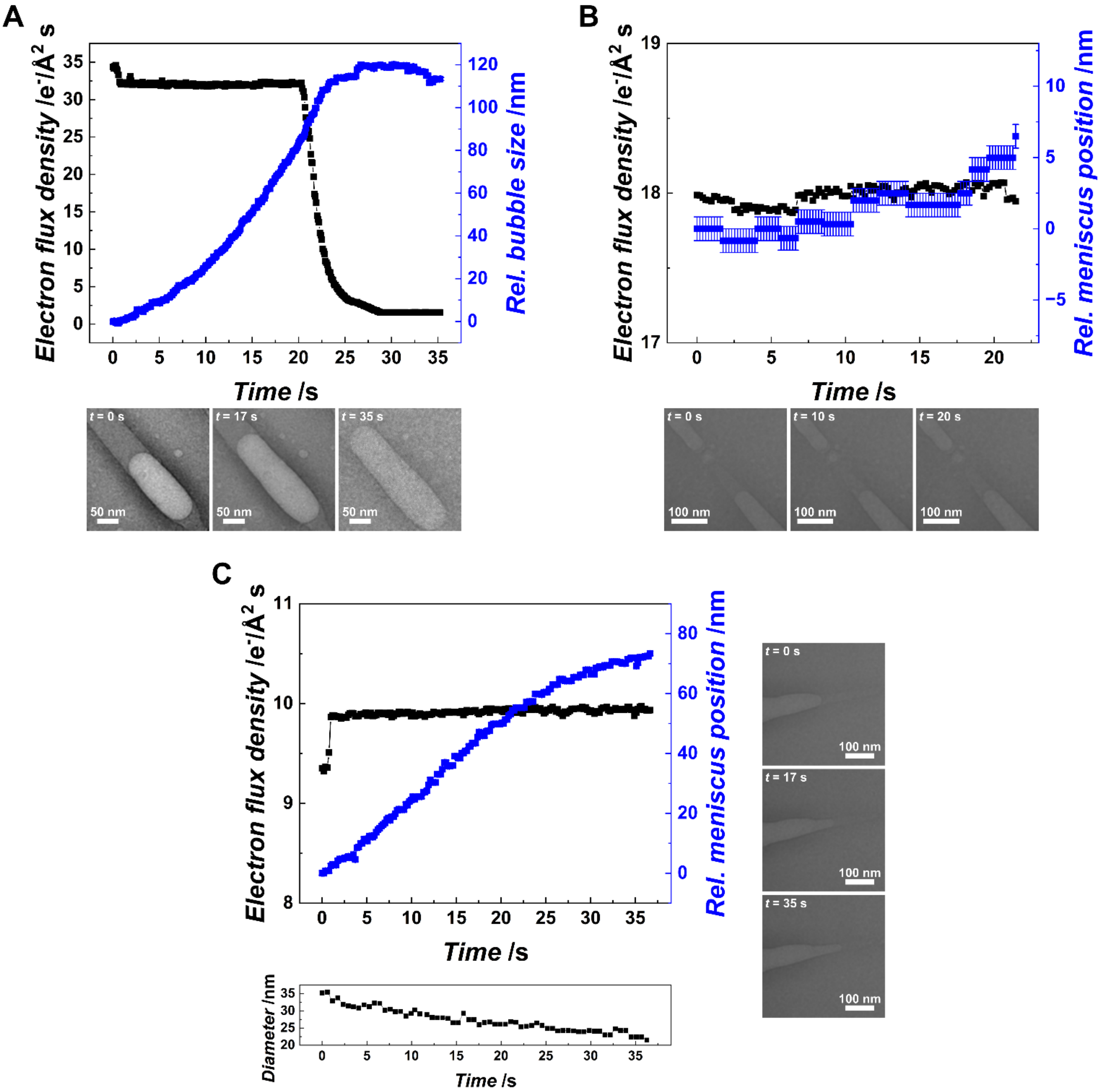

**Figure 4**. Correlations between electron flux density and relative meniscus positions of four different bubbles (A-C) in water-filled carbon-based nanotubes with different diameters. The TEM images below or next to the graphs depict the menisci positions at initial, intermediate, and final time of each experiment, respectively. The complete movies are included in the SI. It has to be noted that the relative bubble size instead of the relative meniscus position was analyzed in (A) because both menisci were visible during the entire measurement. Nanotube inner diameters were in the range of (A) 45-77 nm, (B) 42-58 nm, and (C) 21-65 nm depending on the exact position in the respective nanotube. In (C), the meniscus is observed at inner tube diameters in the range of 21-35 nm. Movies for all respective subfigures are available as Movie S5, Movie S6, and Movie S7 in the supporting material.

Bubble growth over time during *in situ* liquid phase TEM was reported in earlier publications.[19,31–38] However, those publications studied bubble formation in water within the bare *in situ* TEM cell, i.e., water in between electron beam transparent windows such as silicon nitride membranes. Further *in situ* LPTEM publications about bubbles in nanotubes utilized either closed-end nanotubes that were filled with water during their synthesis or they focused on imaging bubbles and water menisci under static conditions.[39–45] In contrast to the existing literature, this work investigates bubble generation and in particular meniscus motion inside nanotubes as spatial confinement. The gas bubbles are trapped inside the nanotubes and motion is solely observed within the confined regions. Bubbles are generated at targeted positions by increasing the electron flux density above certain thresholds. Moreover, altering the electron flux density induces and controls meniscus motion inside the nanotubes. Not only the direction of relative meniscus motion can be adjusted but also the velocity. The meniscus dynamics are appear insensitive to wall friction and must not be confused with spontaneous imbibition, where viscous dissipation and sticking boundary layers govern the motion.[9–11] The meniscus moves only as fast as the gas content of the bubble changes. Since this approach is based on electron flux density tuning while imaging nanostructures, it can be directly transferred to further nanostructure morphologies and materials in order to study liquids in confinement by *in situ* liquid phase TEM.

# 4. Conclusions and Perspective

In summary, the electron flux density can serve not only as an imaging parameter but as an active stimulus for gas-solid interfaces in nanoconfinement. Amorphous carbon-based nanotubes were fabricated by *in situ* TEM thermal annealing of PVP-capped Ag nanowires. The nanotubes were entirely filled with water by drop-casting onto the tubes at the *in situ* chip and their aqueous environment was kept after assembling the *in situ* TEM holder. Focusing the electron beam nucleates gas bubbles at selected positions inside individual tubes. Further alterations of the electron flux density were utilized to control water meniscus motion within the nanotubes. This works demonstrated that water meniscus motion inside nanotubes correlates with the electron flux density profile. Thus, controlling the electron beam enables manipulation of the water menisci or entire gas bubbles in amorphous carbon-based nanotubes. Nevertheless, the flux density profiles were transferred into menisci motion with some time delay which seems to depend on the previous flux densities and duration of the electron beam exposed to specific analyzed nanotubes. Because the motion is quasistatic, the meniscus position reports the gas content of the bubble through the balance between gas pressure and local Laplace pressure. Where the tube widens behind a narrowing, this balance becomes unstable and the meniscus performs a Haines jump.

Although meniscus motion was demonstrated here for amorphous carbon-based nanotubes, we assume that the approach can be easily transferred to different materials and nanostructure morphologies. Systematic studies to understand the mechanism of electron flux density transfer to meniscus motion in detail will be essential in the future. Further, dependencies on the nanotube morphology, diameter, and material could be investigated, as they are expected to determine liquid imbibition. Bubble generation is often caused by radiolysis of the liquid and usually an undesired aspect of *in situ* LPTEM. However, targeted bubble generation in nanoporous systems such as nanotubes could potentially be used to study the material properties, e.g., fluid-wall interactions and surface functionalization which determine contact angles. Further, tracking and understanding meniscus motion in nanoporous materials by *in situ* liquid phase TEM will allow for investigations on smaller length scales than available with other *in situ* characterization techniques. Thus, the herein presented method is especially interesting for *in situ* assessment of the imbibition of various nanostructures by different fluids.

# Acknowledgement

The authors acknowledge funding by the DFG (German Research Foundation) as part of the Excellence Strategy of the Federal Government and the federal states EXC 3120/1 "BlueMat: Water-Driven Materials" (project number 533771286). Claude Opus 5.5 (Anthropic PBC) was used for language and stylistic refinement. The authors rigorously reviewed the text and take full responsibility for the final publication. H.S., A.B., R.S., and E.B. are employees of DENSsolutions, the manufacturer of the *in situ* TEM holder and chips used in this study.

# CRediT author statement

C.H. conceptualization, validation, formal analysis, investigation, data curation, writing – original draft, writing – review & editing, visualization; H.S. conceptualization, methodology, validation, formal analysis, investigation, data curation, writing – review & editing, visualization; A.B. methodology, validation, investigation, writing – review & editing; T.K. conceptualization, validation, writing – review & editing; P.H. writing – review & editing, project administration, funding acquisition; R.S. conceptualization, methodology, validation, resources, writing – review & editing, supervision, project administration, funding acquisition; E.B. conceptualization, methodology, resources, writing – review & editing, supervision, project administration, funding acquisition; M.R. resources, writing – review & editing, supervision, project administration, funding acquisition.

# Supporting material

*In situ* TEM movies of nanotube fabrication and water menisci motion corresponding to the images shown in Figure 1, Figure 2, Figure 3, and Figure 4; bubble stability in confinement.

# Research data

The raw and processed data included in this manuscript are available at https://doi.org/10.15480/882.20396

# Supplementary material

## Electron-beam-controlled gas-liquid interface dynamics of water in confinement

Carina Hedrich,[1,‡,*] Hongyu Sun,[2,‡] Arixin Bo,[2] Tobias Krekeler,[1] Patrick Huber,[3,4,5,6] Ronald Spruit,[2] Eva Bladt,[2] and Martin Ritter.[1]

[1] Electron Microscopy Unit (BeEM), Hamburg University of Technology, Hamburg, Germany
[2] DENSsolutions, Delft, The Netherlands
[3] Institute for Materials and X-ray Physics, Hamburg University of Technology, Hamburg, Germany
[4] Centre for X-ray and Nano Science (CXNS), Deutsches Elektronen-Synchrotron DESY, Hamburg, Germany
[5] Centre for Molecular Water Science CMWS, Deutsches Elektronen-Synchrotron DESY, Hamburg, Germany
[6] United Nations University Hub on Engineering to Face Climate Change at the Hamburg University of Technology, United Nations University Institute of Water, Environment and Health, Hamburg, Germany

[‡] These authors contributed equally.
* Corresponding author

Corresponding author address:
Carina Hedrich
Electron Microscopy Unit (BeEM), Hamburg University of Technology
Eißendorfer Straße 42
21073 Hamburg, Germany
carina.hedrich@tuhh.de

## S1. Supplementary movies

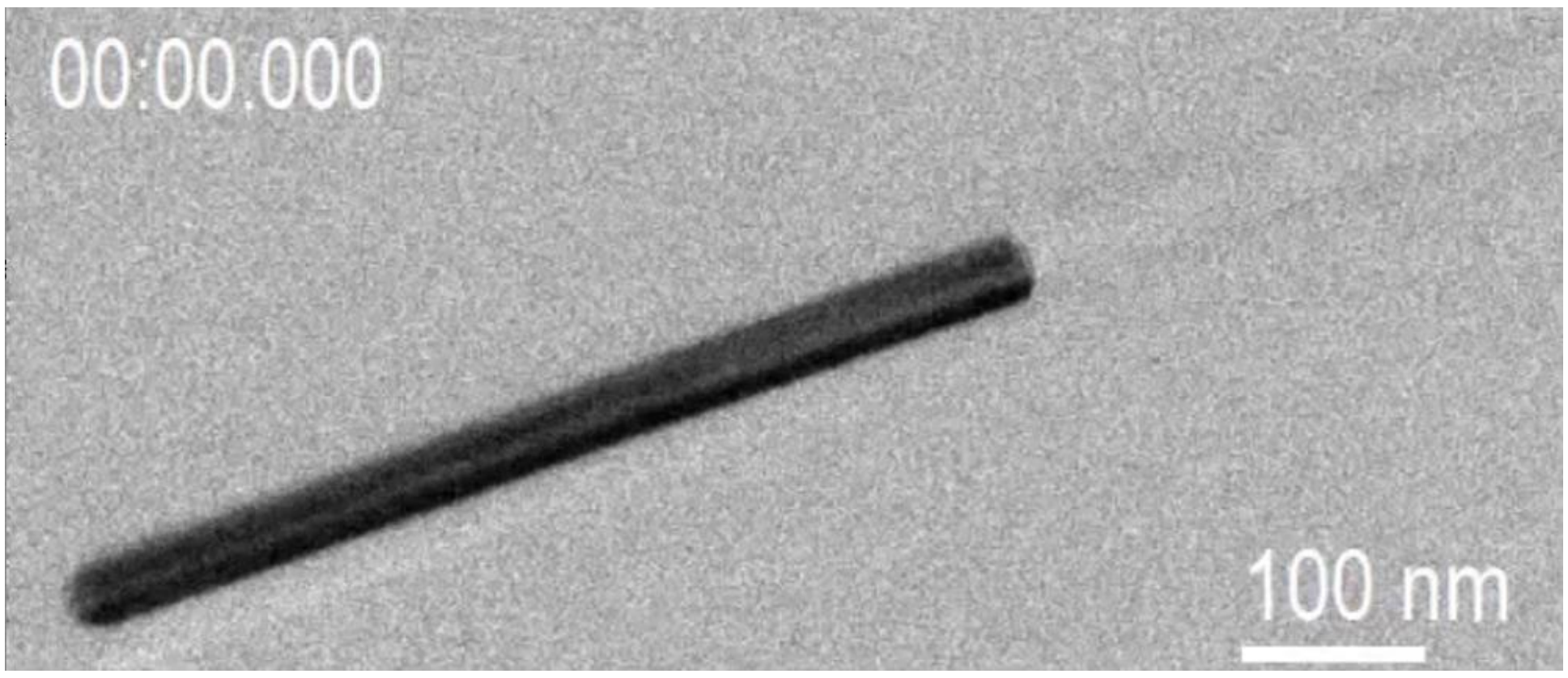

**Movie S1**. *In situ* fabrication of amorphous carbon-based nanotubes by heat treatment in vacuum.

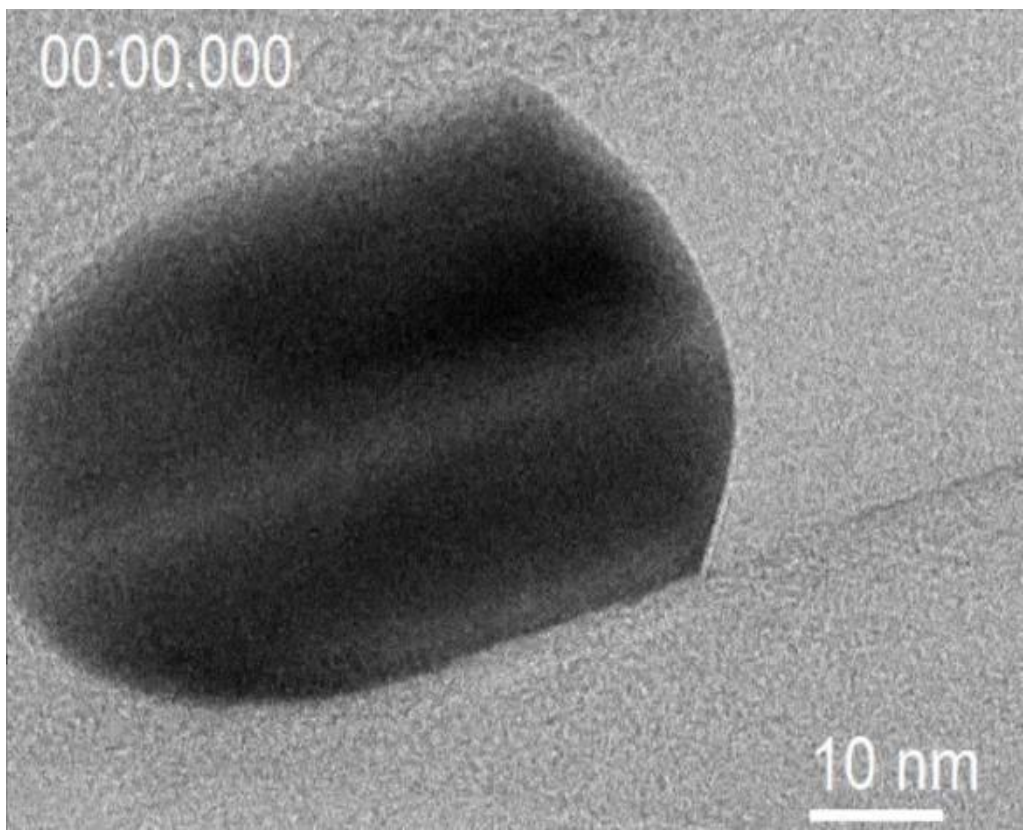

**Movie S2**. Movie of *in situ* fabrication of amorphous carbon-based nanotubes showing the removal of the last remaining Ag.

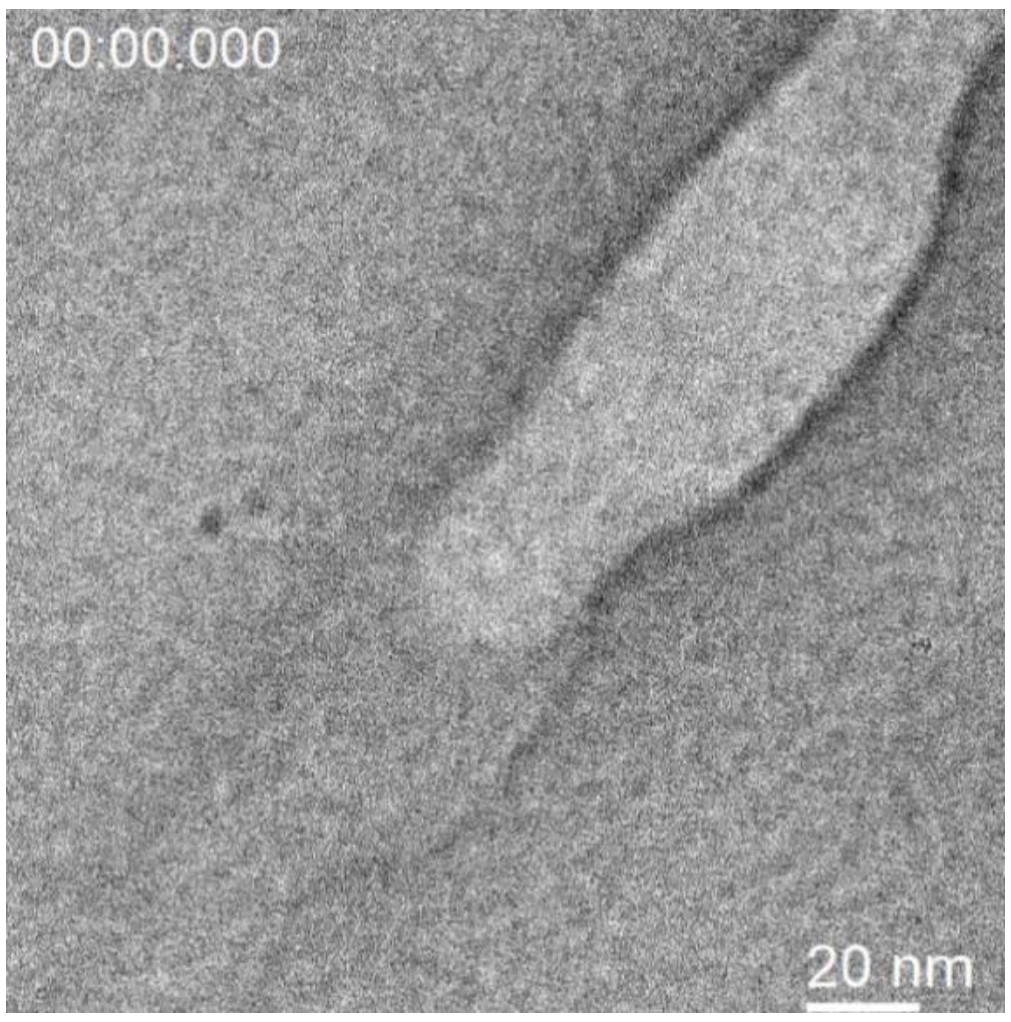

**Movie S3**. Movie of the meniscus motion experiment shown in Figure 2. Note that ten individual frames of the original data are combined and averaged in this movie to enhance the contrast.

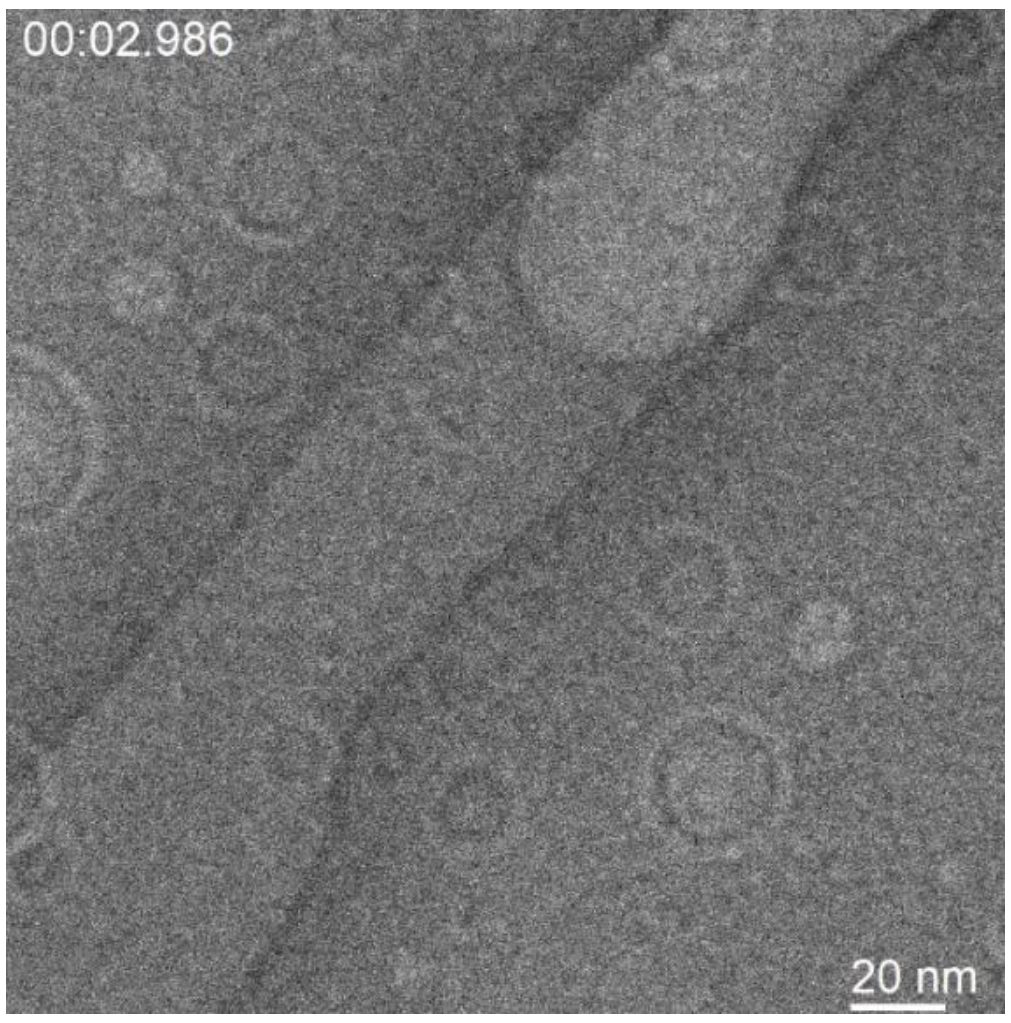

**Movie S4**. Movie of the meniscus motion experiment shown in Figure 3. Note that ten individual frames of the original data are combined and averaged in this movie to enhance the contrast.

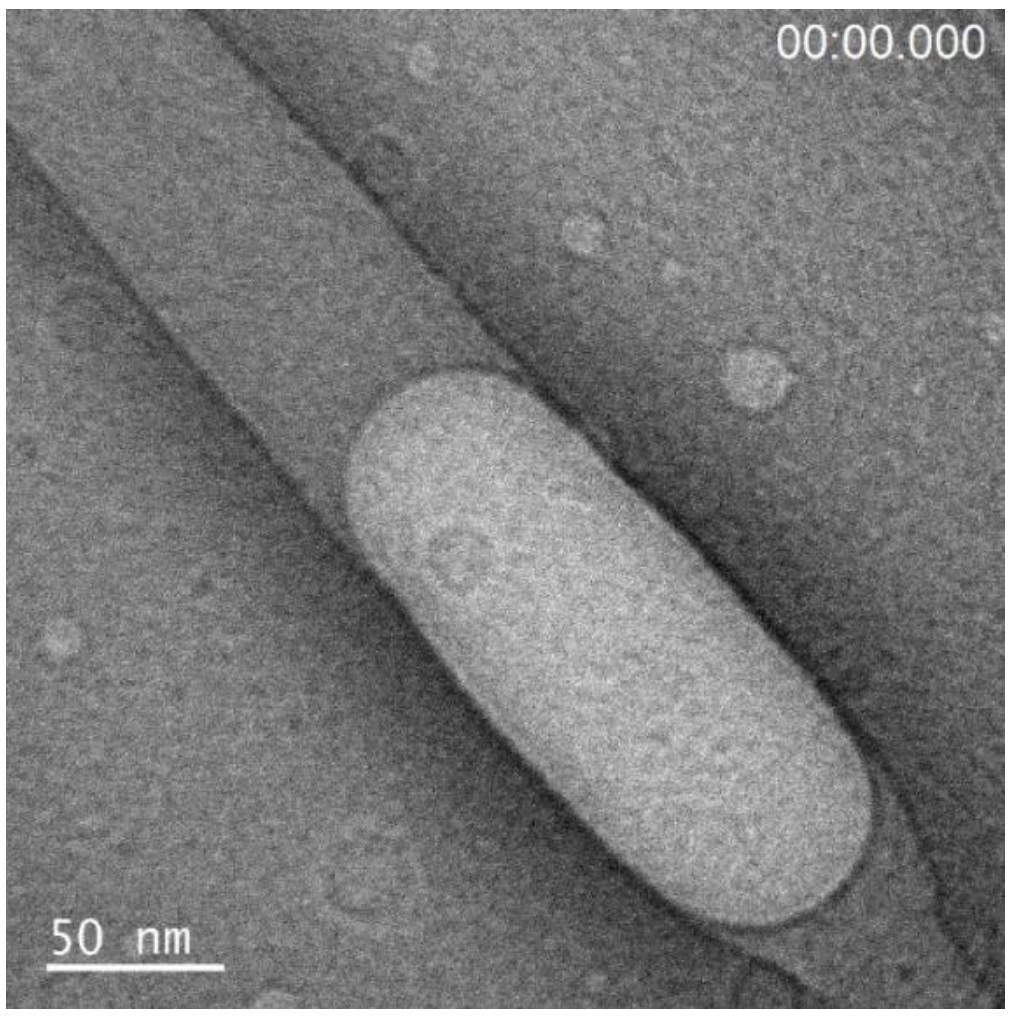

**Movie S5**. Movie of the meniscus motion experiment shown in Figure 4A. Note that ten individual frames of the original data are combined and averaged in this movie to enhance the contrast.

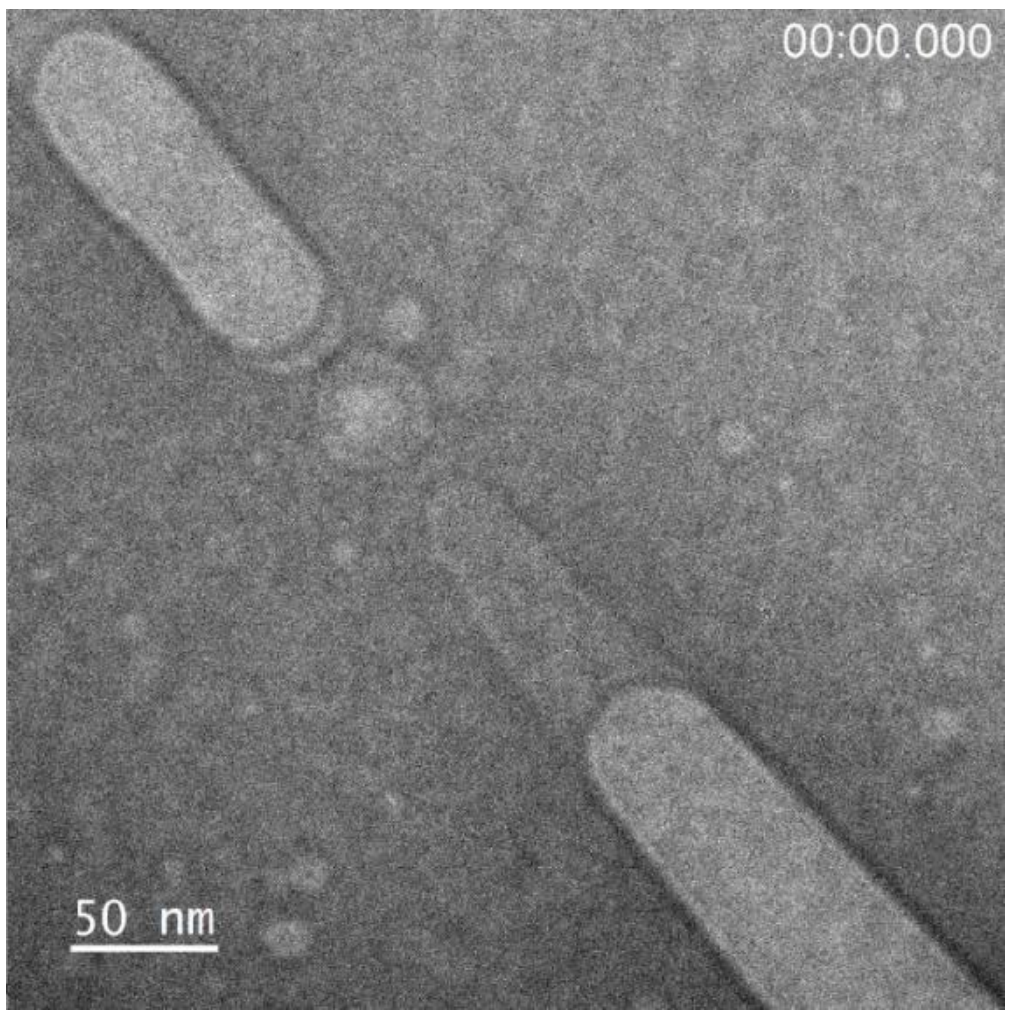

**Movie S6**. Movie of the meniscus motion experiment shown in Figure 4B. Note that ten individual frames of the original data are combined and averaged in this movie to enhance the contrast.

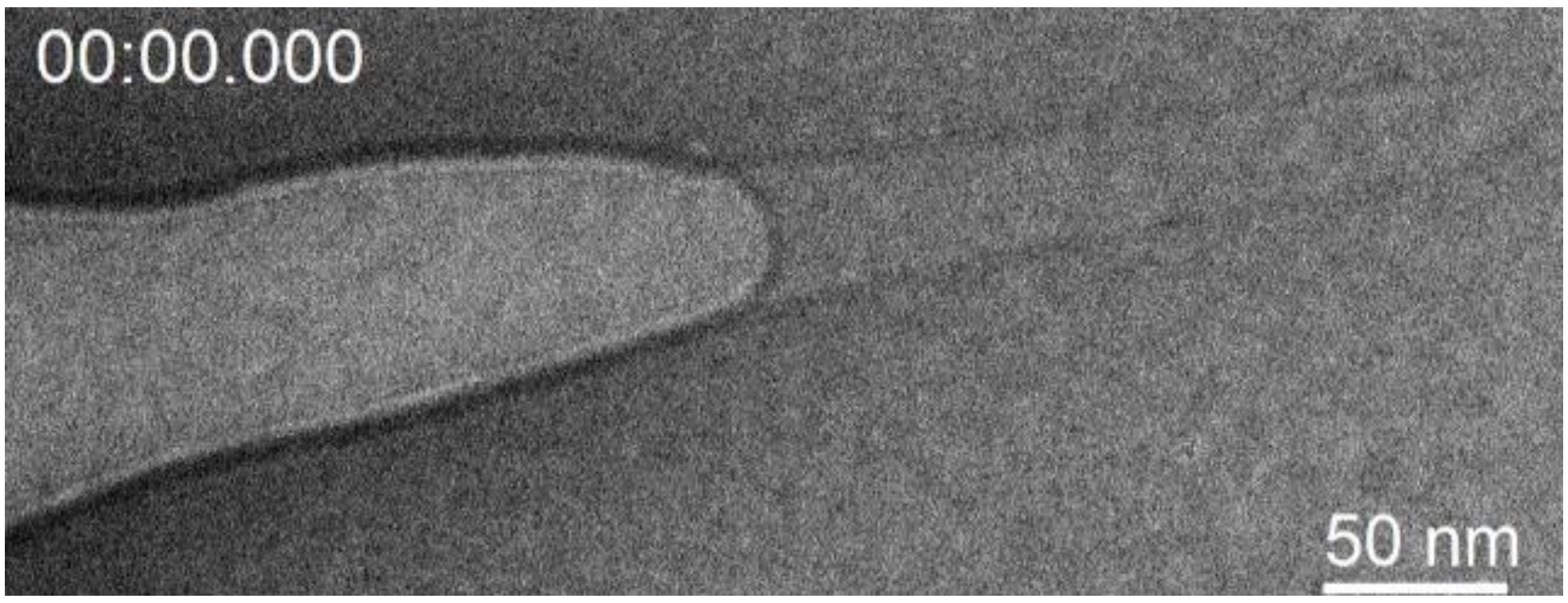

**Movie S7**. Movie of the meniscus motion experiment shown in Figure 4C. Note that ten individual frames of the original data are combined and averaged in this movie to enhance the contrast.

# S2. Bubble stability in confinement

A bubble that is not dissolving requires the dissolved-gas overpressure to at least match the Laplace pressure, $P_{\text{Laplace}} \geqslant 2\gamma \cos(\theta)/r$. Figure S8 maps the required overpressure over tube radius and contact angle. Bulk radiolysis is considered to supply only a few bar of overpressure at the applied dose rates based on the kinetics described by the model of Schneider *et al*.[1] Following, the nanotubes confine the bubbles and enable higher gas pressures inside. Radiolytic species, especially $OH^{\cdot}$ radicals might be scavenged by the amorphous carbon walls which could alter the wall chemistry and structure over time. Such scavenging might potentially be a reason for the unexplained behavior in zone IV of Figure 2 but requires further investigation.

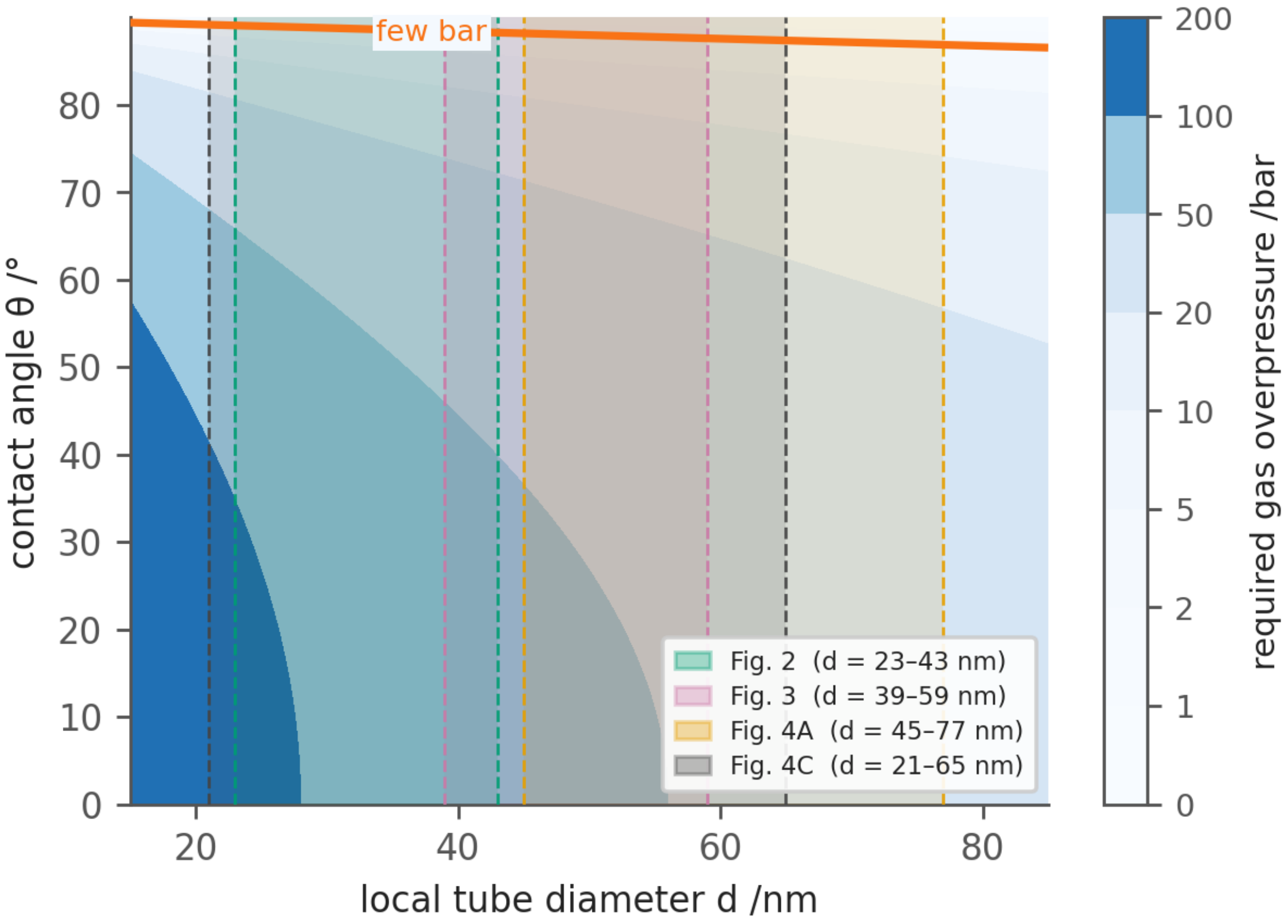

**Figure S8**. Gas overpressure $2\gamma \cos(\theta)/r$ required to sustain a bubble, as a function of local tube radius and contact angle. Orange line: maximum overpressure from bulk radiolysis (few bar). Dashed lines and colored area: tube diameter at the analyzed menisci.